\documentclass[preprint,12pt]{elsarticle}
\usepackage{amsmath,amssymb}
\usepackage{graphicx}
\usepackage{placeins}
\usepackage{booktabs,array,tabularx}
\usepackage{algorithm,algorithmic}
\usepackage{xcolor}
\usepackage[colorlinks=true,linkcolor=blue!60!black,citecolor=blue!60!black,urlcolor=blue!60!black]{hyperref}
\hypersetup{pdfauthor={Bei Zhou et al.}}
\newcommand{\vect}[1]{\boldsymbol{#1}}
\newcommand{\dd}{\,\mathrm{d}}
\newcommand{\Grad}{\operatorname{Grad}}
\newcommand{\Div}{\operatorname{Div}}

\usepackage{caption}
\usepackage[
  a4paper,
  left=2.5cm,
  right=2.5cm,
  top=2cm,
  bottom=2cm,
  headheight=21pt,
  headsep=2\baselineskip
]{geometry}

\begin{document}
\begin{frontmatter}
\title{TorchCor 2.0: GPU-accelerated finite element simulation environment for coupled multiscale electrophysiology, biomechanics and haemodynamics}

\author[a]{Bei Zhou\corref{author}}
\author[a]{Edward Ashton}
\author[a]{Cristobal Rodero}
\author[a]{Aditi Kulkarni}
\author[a]{Ludovica Cicci}
\author[a]{Shuang Qian}
\author[a]{Wei Zhong}
\author[a]{Cesare Corrado}
\author[a]{Maximilian Balmus}
\author[a]{Arthur Lefebvre}
\author[b]{Steven Niederer}

\cortext[author]{Corresponding author.\\\textit{E-mail address:} bei.zhou@imperial.ac.uk}
\address[a]{National Heart and Lung Institute, Imperial College London, UK}
\address[b]{Stanford Cardiovascular Institute, Stanford University, USA}

\begin{abstract}
The heart combines electrical excitation, active tissue deformation and blood transport through a closed circulatory system. Organ-level simulations of these coupled processes have traditionally relied on CPU clusters, particularly when calibration and uncertainty analysis require repeated calculations. We present \mbox{TorchCor~2.0}, a finite element framework built on PyTorch that extends the verified monodomain electrophysiology of \mbox{TorchCor~1.0} with twelve-lead electrocardiograms (ECGs) computed from a heart--torso model, nonlinear mechanics, electromechanics and cardiovascular system simulations. The framework estimates the unloaded reference state and computes active tissue deformation under changing loads. Chamber pressure and volume follow from the coupled effects of excitation, tissue material properties, pericardium boundary conditions and the closed circulation. Cellular and constitutive models, finite element assembly, and the large electrical and mechanical solves share a GPU tensor representation, so components can be run independently or coupled. Mechanical results lie within the ranges of community benchmarks, twelve-lead ECGs match a reference simulation with a mean correlation coefficient of 1.00, and four-chamber pressure--volume loops were replicated with a root mean square error within 0.95~mL and 1.01~mmHg  in every chamber. In this four-chamber example, using reaction--eikonal excitation and 1.66 million displacement unknowns, five cardiac cycles complete in 2.4~hours on one NVIDIA GeForce RTX~5090 GPU.
\end{abstract}

\end{frontmatter}
\clearpage

\section{Introduction}
\label{sec:introduction}

Computational cardiac models link cellular excitation and myocardial properties to the electrical and mechanical function of the heart~\cite{quarteroni2017integrated,fedele2023wholeheart}. Electrical activation generates the currents underlying the electrocardiogram (ECG) and initiates contraction, while interactions between the deforming chambers and the circulation determine filling and ejection. Modelling these processes together allows the consequences of altered activation or contractility to be studied in terms of electrical activity, myocardial deformation and chamber pressure–volume dynamics~\cite{regazzoni2022closedloop,rodero2026remodeling}. Model calibration, sensitivity analysis and uncertainty quantification require these calculations to be repeated across many parameter choices, making computational cost a practical constraint~\cite{niederer2021scaling}.

Established simulation environments provide the physiological models and numerical methods needed for these studies. openCARP supports cardiac electrophysiology~\cite{plank2021opencarp}, CARPentry supports whole-heart electromechanics with closed-loop circulatory coupling~\cite{augustin2021closedloop}, and other finite element frameworks combine electrical activation and tissue deformation~\cite{mirams2013chaste,gerach2021digitaltwins}. Parallel central processing unit (CPU) methods have enabled anatomically detailed whole-heart simulations~\cite{augustin2016wholeheart}, while graphics processing unit (GPU) implementations have demonstrated acceleration of electrophysiology~\cite{mena2015gpu,neic2012gpubidomain,kabus2026pigreads}, electromechanics~\cite{vigueras2014gpgpu} and fluid--structure--electrophysiology coupling~\cite{viola2022fsei}. Making such simulations accessible on a single workstation GPU requires an implementation that combines efficient numerical solution, extensible model definitions and verification of the coupled calculations.

TorchCor~1.0 established a verified, GPU-accelerated monodomain electrophysiology solver~\cite{zhou2026torchcor}. Here we present TorchCor~2.0, an open-source finite element framework that extends this foundation with reaction--eikonal excitation, twelve-lead ECG computation and coupled electromechanics with closed-loop circulation. Reaction--eikonal excitation uses wave-arrival times to trigger local cellular dynamics, reducing the computational cost of propagation for paced activation~\cite{neic2017reactioneikonal}. Myocardial voltages provide the sources for a heart--torso volume-conductor model, which computes the twelve-lead ECG using reciprocal lead fields~\cite{potse2018ecg}. Calcium transients drive active tension and nonlinear tissue deformation, while coupling the four chambers to the circulation determines their pressure--volume responses. Recovery of an unloaded reference configuration and pericardial restraint support the use of anatomical geometries. Together, these extensions allow electrical signals and mechanical and haemodynamic responses to be investigated within the same software framework.

The coupled calculation introduces computational demands beyond those of the original electrophysiology solver. Deformation-dependent material responses and large mechanical systems must be evaluated, assembled and solved repeatedly, while chamber pressures must remain consistent with both wall deformation and circulatory flow. To address these demands, we extend PyTorch tensor representation~\cite{paszke2019pytorch} to constitutive evaluation, nonlinear finite element assembly and the large mechanical solves. Memory-bounded assembly limits device-memory use, and GPU algebraic multigrid preconditioning supports the solution of large, nearly incompressible displacement systems. Wall deformation and chamber pressures are solved together to satisfy force balance and agreement between mechanical and circulatory chamber volumes. The modular design allows components to be used independently or coupled, and cellular and constitutive models to be implemented without hand-written GPU kernels.

We evaluate the new implementations through community benchmarks, reference simulations and numerical analysis. Passive and active mechanics are assessed against the quasistatic benchmarks of Land et al.~\cite{land2015mechanics}, and dynamic ventricular mechanics against those of Ar\'ostica et al.~\cite{arostica2025benchmark}. We compare twelve-lead ECGs with published reference signals~\cite{cicci2026personalising} and assess four-chamber electromechanics driven by reaction--eikonal excitation against reference pressure--volume trajectories~\cite{rodero2026remodeling}. Further analyses examine mesh and time-step sensitivity, convergence across successive cardiac cycles, volume consistency and linear-solver performance. A four-chamber case with 1.66 million displacement unknowns demonstrates five cardiac cycles in 2.4~hours on a single GPU, with every time step satisfying the prescribed nonlinear convergence tolerances.

\section{Methods}
\label{sec:methods}

\begin{figure*}[!htb]
 \centering
 \includegraphics[width=\textwidth]{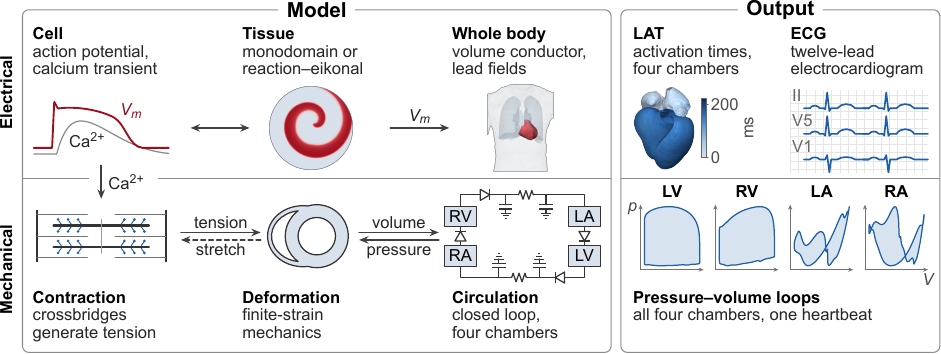}
 \caption{Overview of the coupled physical models. Cellular excitation and tissue propagation provide the myocardial transmembrane potential ($V_m$), from which the twelve-lead electrocardiogram (ECG) is computed. Intracellular calcium ($\mathrm{Ca}_i$) drives active tension, while tissue deformation feeds stretch back into force generation. Chamber deformation and circulation jointly determine the pressure--volume response. The cell--tissue link is either monodomain propagation, which couples cellular kinetics to tissue conduction, or reaction--eikonal excitation, in which the local activation time (LAT) triggers excitation at each site. RA, LA, RV and LV denote the right and left atria and ventricles.}
 \label{fig:overview}
\end{figure*}

Myocardial excitation gives rise to electrical signals at the body surface and initiates contraction of the heart (Fig.~\ref{fig:overview}). To compute the ECG, we use the transmembrane voltage $V_m$ in the myocardium $\Omega_h$ as the source for the conduction problem in the heart--torso domain $\Omega_T$. Electrical propagation and ECG evaluation use fixed geometries.

In the electromechanical model, intracellular calcium $\mathrm{Ca}_i$ drives active tension, while fibre stretch feeds back on force generation. We describe tissue deformation relative to the solid reference domain $\Omega_0$, which may include non-contractile structures as well as myocardium. Chamber pressures load the walls and drive blood flow through a closed-loop lumped-parameter circulation. We determine these pressures together with wall deformation so that the chamber volumes computed from the deformed walls agree with those predicted by the circulation. Below, we formulate the electrical and ECG models (Section~\ref{sec:excitation}), the coupled biomechanical and haemodynamic models (Section~\ref{sec:biomechanics}), the unloading and coupled numerical solution (Section~\ref{sec:numerics}) and their implementation on a single GPU (Section~\ref{sec:gpu-implementation}). Supplementary Section~S1 gives further formulation details, and Supplementary Section~S2 the settings of each application.

\subsection{Electrophysiology and twelve-lead ECG}
\label{sec:excitation}


\subsubsection{Monodomain propagation}

We describe the myocardial fibre and sheet architecture~\cite{holzapfel2009myocardium} using a local orthonormal frame~\cite{bayer2012rulebased}, with $\vect f_0$ along the fibres, $\vect s_0$ within the sheet plane and perpendicular to the fibres, and $\vect n_0$ normal to the sheet plane. These directions vary with position and are prescribed on the fixed mesh geometry; in mechanics, they refer to the reference solid configuration.

We briefly summarise the monodomain formulation used in TorchCor 1.0 to simulate electrical propagation~\cite{zhou2026torchcor}. At the tissue scale, current balance and the local ionic kinetics give
\begin{align}
 \chi C_m\partial_t V_m
 -\nabla\cdot(\vect\sigma_m\nabla V_m)
 &=\chi\bigl(I_{\mathrm{stim}}-I_{\mathrm{ion}}(V_m,\vect w)\bigr),
 \label{eq:monodomain}\\
 \partial_t\vect w&=\vect g(V_m,\vect w).
 \label{eq:ionic}
\end{align}
Here $\vect\sigma_m$ is the effective monodomain conductivity tensor, $\chi$ is membrane area per tissue volume, and $C_m$ is capacitance per membrane area. The state vector $\vect w$ contains channel gates and ionic concentrations, including intracellular calcium $\mathrm{Ca}_i$ in the ionic models used for electromechanics. The cellular ionic model specifies the ionic current $I_{\mathrm{ion}}$ and the evolution law $\vect g$, while $I_{\mathrm{stim}}$ is an applied membrane current. The boundary is electrically insulating; on a thin atrial surface, the gradient and divergence are understood tangentially. In ventricular myocardium, conduction is fastest along the local fibre direction $\vect f_0$ and can also differ between the sheet ($\vect s_0$) and sheet-normal ($\vect n_0$) directions~\cite{hooks2007laminar}, so that $\vect\sigma_m$ is orthotropic in the local frame.

Continuous linear finite elements approximate $V_m$ on triangular or tetrahedral meshes, and local ionic evolution is combined with a semi-implicit diffusion update. Gates with a relaxation form are advanced with Rush--Larsen integration~\cite{rush1978membrane}, and the diffusion update is Crank--Nicolson. For a fixed mesh, conductivity field and time step, the solver assembles the diffusion system once and stores its matrix in compressed sparse row format. At each electrical step, PyTorch tensor operations advance the ionic states in parallel across nodes assigned to the same cell model, and a Jacobi-preconditioned conjugate-gradient solve then updates the nodal voltages, reusing the matrix and preconditioner throughout the simulation.

\subsubsection{Reaction--eikonal excitation}

TorchCor~2.0 adds reaction--eikonal excitation, an established approach in ECG modelling~\cite{gillette2021ecgtwin} and four-chamber electromechanics~\cite{augustin2021closedloop,strocchi2023gsa,rodero2026remodeling}. Monodomain simulations require a fine mesh to resolve the depolarisation front. Reaction--eikonal models can compute wave-arrival times on a coarser mesh and use them to trigger local action potentials, reducing the computational cost of propagation~\cite{neic2017reactioneikonal}. The activation time $\tau$, at which the depolarisation wavefront arrives, satisfies
\begin{equation}
 \sqrt{\nabla\tau^{\mathsf T}\vect D_v\nabla\tau}=1,
 \qquad
 \vect D_v=v_f^2\vect f_0\otimes\vect f_0
 +v_s^2\vect s_0\otimes\vect s_0
 +v_n^2\vect n_0\otimes\vect n_0,
 \label{eq:eikonal}
\end{equation}
with prescribed initial activation times at stimulus sites. Here $v_f$, $v_s$ and $v_n$ are the conduction velocities along the local fibre, sheet and sheet-normal directions, respectively. The geometric and metric coefficients of the local updates of the fast iterative method~\cite{fu2013fim} are precomputed once on the GPU. Each Jacobi-type sweep then updates, in parallel, every element vertex from its opposite face, or from its opposite edge on triangles, and keeps the smallest candidate at each vertex by a parallel minimum reduction. Sweeps continue until the maximum change in nodal arrival time falls below the prescribed tolerance.

In the reaction--eikonal formulation without diffusion, the arrival field triggers a local depolarising current in the membrane equation,
\begin{equation}
 C_m\partial_t V_m=-I_{\mathrm{ion}}(V_m,\vect w)
                   +I_{\mathrm{foot}}(t-\tau,V_m),
 \label{eq:re-reaction}
\end{equation}
while the ionic states obey Eq.~\eqref{eq:ionic}. We use an exponential depolarising current adapted from Neic et al.~\cite{neic2017reactioneikonal}, which acts for a maximum duration after each trigger while $V_m$ is below a cutoff voltage. Because this formulation omits diffusion, we can advance these local equations independently at each node in parallel on the GPU. The reaction--eikonal-plus formulation retains diffusion~\cite{neic2017reactioneikonal}. Both formulations retain voltage dynamics for ECG evaluation and, for calcium-resolving ionic models, calcium dynamics for contraction.

\subsubsection{Heart--torso lead fields}
\label{sec:ecg-method}

In TorchCor~2.0, the heart--torso finite element model extends the calculation from myocardial transmembrane voltages to electrode potentials using the reciprocal lead-field method described by Potse~\cite{potse2018ecg}. At cardiac frequencies, the heart and torso can be treated as a quasistatic volume conductor. Let $\phi$ denote the extracellular potential in the myocardium and the conductor potential elsewhere. The forward problem is
\begin{equation}
 -\nabla\cdot(\vect G\nabla\phi)
 =\nabla\cdot(\vect\sigma_i^{\mathrm{ext}}\nabla V_m),
 \qquad
 \vect G=\begin{cases}
 \vect\sigma_i+\vect\sigma_e,&\vect x\in\Omega_h,\\
 \vect\sigma_T,&\vect x\in\Omega_T\setminus\Omega_h,
 \end{cases}
 \label{eq:torso}
\end{equation}
where $\vect\sigma_T$ is the conductivity of the surrounding tissues, $\vect\sigma_i$ and $\vect\sigma_e$ are the intra- and extracellular conductivity, and $\vect\sigma_i^{\mathrm{ext}}$ equals $\vect\sigma_i$ in the myocardium and vanishes elsewhere. No current leaves the body surface, and regional torso conductivities represent structures such as the lungs and blood pools.

With $\vect A_T$ the grounded heart--torso conductivity matrix and $-\vect B_i\vect v(t)$ the current source assembled from the intracellular conductivity and the myocardial voltages $\vect v(t)$, the discrete forward problem is $\vect A_T\vect\phi(t)=-\vect B_i\vect v(t)$, with $\vect\phi(t)$ measured relative to the right-leg electrode. Electrical reciprocity~\cite{plonsey1963reciprocity} allows us to compute the signal $U_e(t)$ of electrode $e$ without solving the forward problem at each time point. For each electrode, we compute the reciprocal potential field $\vect z_e$ by applying a unit current at $e$ with the reference as its return:
\begin{equation}
 \vect A_T\vect z_e=\vect\ell_e,\qquad
 U_e(t)=\vect\ell_e^{\mathsf T}\vect\phi(t)
       =-\vect z_e^{\mathsf T}\vect B_i\vect v(t)
       =\vect q_e^{\mathsf T}\vect v(t).
 \label{eq:leadfield}
\end{equation}
Here $\vect\ell_e$ is the measurement vector and $\vect q_e=-\vect B_i^{\mathsf T}\vect z_e$ is the electrode sensitivity vector, which assigns each myocardial node a weight describing the contribution of its transmembrane voltage to $U_e(t)$. We assemble the heart--torso matrix from linear tetrahedral elements on the GPU, and the GPU conjugate gradient solver reuses the same grounded matrix and Jacobi preconditioner for the nine electrodes other than the right-leg reference. The limb, augmented and precordial leads are then formed from the electrode potentials, with the precordial leads referenced to Wilson's central terminal.

\subsection{Coupled biomechanics and haemodynamics}
\label{sec:biomechanics}

\subsubsection{Finite-strain tissue mechanics}
\label{sec:mechanics-method}

Let $\vect x=\vect X+\vect u(\vect X,t)$ map a reference position $\vect X$ to its deformed position $\vect x$, with displacement $\vect u$. We use the deformation gradient $\vect F=\vect I+\Grad\vect u$, the local volume ratio $J=\det\vect F$, the right Cauchy--Green tensor $\vect C=\vect F^{\mathsf T}\vect F$, the Green--Lagrange strain $\vect E=\tfrac12(\vect C-\vect I)$ and the fibre stretch $\lambda_f=\sqrt{\vect f_0\cdot\vect C\vect f_0}$. Balance of linear momentum in the reference domain gives
\begin{equation}
 \rho_0\ddot{\vect u}-\Div\vect P=\vect b_0,
 \qquad
 \vect P=\vect P_{\mathrm{pas}}+\vect P_{\mathrm{act}}+
 \vect P_{\mathrm{vis}}.
 \label{eq:momentum}
\end{equation}
Here $\rho_0$ is reference density, $\vect b_0$ is body force per reference volume, and $\vect P$ is first Piola--Kirchhoff stress. Its contributions are passive elasticity, active contraction and, when included, viscous stress. Quasistatic mechanics follows by omitting inertia.

For a passive strain-energy density $W_{\mathrm{pas}}$ per reference volume, the stress is $\vect P_{\mathrm{pas}}=\partial W_{\mathrm{pas}}/\partial\vect F$. We represent the transversely isotropic passive response using the Guccione material law~\cite{guccione1991passive}:
\begin{align}
 W_G&=\frac{C_G}{2}\left(\exp Q-1\right),\label{eq:guccione}\\
 Q&=b_fE_{ff}^2+b_t(E_{ss}^2+E_{nn}^2+2E_{sn}^2)
       +2b_{fs}(E_{fs}^2+E_{fn}^2),\nonumber
\end{align}
where $E_{ab}$ are the components of $\vect E$ in the local fibre, sheet and sheet-normal frame. $C_G$ sets the stress scale, and the dimensionless $b$ coefficients set the anisotropic stiffness. An isochoric variant, the orthotropic Holzapfel--Ogden law~\cite{holzapfel2009myocardium} and, for isotropic non-contractile regions, a neo-Hookean energy are also available. The resistance to tissue volume change completes the passive response. In the whole-heart simulation, $W_{\mathrm{pas}}$ combines the material strain energy with the volumetric penalty
\begin{equation}
 W_{\mathrm{vol}}(J)=\frac{\kappa}{2}(\ln J)^2,
 \label{eq:volume-penalty}
\end{equation}
with a finite bulk modulus $\kappa$. For the quasistatic benchmark calculations (Section~\ref{sec:mechanics-results}), we use a mixed displacement--pressure formulation with projected volume constraints, solved by an augmented-Lagrangian iteration. The volumetric penalty and augmented-Lagrangian formulations help regularise the tangent and improve solver stability~\cite{land2015stability}. The stress and material tangent are evaluated in the local material frame at each quadrature point; these constitutive evaluations are independent across quadrature points and run in parallel on the GPU.

Chamber pressure acts as a follower load on the deforming endocardium, $\vect P\vect N=-p_cJ\vect F^{-\mathsf T}\vect N$, where $\vect N$ is the outward reference normal of the solid. We represent pericardial restraint with a Robin boundary condition on the epicardium. Springs of spatially varying stiffness resist displacement normal to the surface while allowing tangential sliding. Strocchi et al.~\cite{strocchi2020pericardium} found that omitting this restraint in their four-chamber model allowed the ventricular free walls to bulge outwards and the apex to move too far towards the base during isovolumic contraction. At the veins, separate springs resist displacement in all directions.

\subsubsection{Excitation--contraction coupling}
\label{sec:contraction}

Calcium-dependent activation and length-dependent crossbridge dynamics link cellular excitation to continuum muscle force~\cite{hunter1998mechanics}. Here, the Land model~\cite{land2017contraction} describes calcium-dependent recruitment and transitions between unbound, weakly bound and strongly bound crossbridge populations. With local contraction state $\vect z$,
\begin{equation}
 \dot{\vect z}=\vect h(\vect z,\mathrm{Ca}_i,\lambda_f,\dot\lambda_f),\qquad
 T_a=h_\ell(\lambda_f)\frac{T_{\mathrm{ref}}}{r_s}
 \left[X_s(1+\zeta_s)+X_w\zeta_w\right].
 \label{eq:contraction}
\end{equation}
Here $X_s,X_w$ are crossbridge fractions, $\zeta_s,\zeta_w$ their distortion states, $r_s$ a reference bound fraction, $T_{\mathrm{ref}}$ a reference tension scale and $h_\ell$ the length-dependence function. The four-chamber electromechanical simulation interprets $T_a$ as the active first-Piola fibre traction magnitude:
\begin{equation}
 \vect P_{\mathrm{act}}=T_a
 \frac{\vect F\vect f_0}{\lambda_f}\otimes\vect f_0.
 \label{eq:active-stress}
\end{equation}
In the Land and Ar\'ostica verification problems, the prescribed active tension $T_a$ instead enters the second Piola--Kirchhoff stress directly.

Electrical and contraction dynamics use smaller time steps than mechanics. During these substeps, the new deformation is not yet known, so contraction uses a linear interpolation between the two preceding accepted nodal stretch states. This supplies stretch and shortening rate with a one-step lag. The sensitivity of active tension to the deformation being computed is then represented by the active-stiffness stabilisation of Regazzoni and Quarteroni~\cite{regazzoni2021staggered}:
\begin{equation}
 T_a^\star=\widehat T_a+K_a(\lambda_f-\lambda_f^{\mathrm{ref}}),
 \qquad K_a=\frac{\partial\dot T_a}{\partial\dot\lambda_f}.
 \label{eq:active-stabilisation}
\end{equation}
Before each mechanical solve, we average nodal tension and active stiffness within each contractile element to obtain $\widehat T_a$ and $K_a$, and $\lambda_f^{\mathrm{ref}}$ is the element's fibre stretch at the last accepted step. During the mechanical solve, these two coefficients remain fixed while the corrected tension $T_a^\star$ varies with the trial fibre stretch. We use this tension in the active-stress law, Eq.~\eqref{eq:active-stress}, to evaluate the force residual and its tangent.

\subsubsection{Circulation and volume coupling}
\label{sec:circulation}

The closed circulation submodel uses the vascular and valve components of CircAdapt~\cite{arts2005circadapt,walmsley2015multipatch} to represent systemic and pulmonary loading through compliant vessels, peripheral resistance and flow inertia. These components are coupled to three-dimensional chamber mechanics following Augustin et al.~\cite{augustin2021closedloop}. The circulation state $\vect y$ comprises four chamber volumes, four vascular volumes and six flow variables, and evolves as
\begin{equation}
 \frac{\dd\vect y}{\dd t}=\vect f_c(\vect y,\vect p),
 \label{eq:circulation-state}
\end{equation}
where $\vect p$ contains the four chamber pressures. Summing the compartment balances gives conservation of total blood volume. We determine the chamber pressures from the coupled wall deformation and circulation, replacing CircAdapt's lumped chamber mechanics.

For each chamber, capping the valve and vessel orifices closes the endocardial surface $\Gamma_c(\vect u)$ with outward cavity normal $\vect n_c$, giving the geometric volume $V_c^{\mathrm{3D}}$. Each chamber must satisfy
\begin{align}
 V_c^{\mathrm{3D}}(\vect u)&=\frac13\int_{\Gamma_c(\vect u)}
 \vect x\cdot\vect n_c\dd a,
 \label{eq:cavity-volume}\\
 r_{V,c}(\vect u,\vect p)&=V_c^{\mathrm{3D}}(\vect u)
                    -V_c^{\mathrm{0D}}(\vect p)=0,
 \qquad c\in\{\mathrm{LV,RV,LA,RA}\}.
 \label{eq:volume-constraint}
\end{align}
The subscripts LV, RV, LA and RA denote the left ventricle, right ventricle, left atrium and right atrium, respectively. The circulation predicts the end-of-step chamber volume $V_c^{\mathrm{0D}}(\vect p)$ from the preceding volume and the net flow into the chamber over the step. During a nearly isovolumic phase, for example, active tension and chamber pressure can change substantially while the enclosed volume changes little. For each trial set of four chamber pressures, the 14-variable circulation model is integrated from the last accepted state using fourth-order Runge--Kutta substeps, while the four cavity volumes are evaluated over the deformed endocardial surfaces.

\subsection{Unloading and coupled numerical solution}
\label{sec:numerics}

\subsubsection{Recovery of the unloaded configuration}

An anatomy obtained from imaging at end diastole is already loaded. Treating it as stress free would alter the subsequent pressure--volume response. We therefore recover an unloaded configuration by repeatedly inflating a trial reference geometry and correcting its mismatch with the observed shape, following the backward-displacement approach~\cite{sellier2011inverse} with Aitken acceleration and backtracking as in Marx et al.~\cite{marx2022unloading}. The resulting reference geometry is inflated to the initial chamber pressures before active contraction begins.

\subsubsection{Discretisation and pressure coupling}

Mechanical displacements use conforming linear or quadratic tetrahedra, or quadratic hexahedra, according to the problem. Time-dependent mechanics uses generalized-$\alpha$ integration~\cite{chung1993alpha,jansen2000alpha,augustin2021closedloop}; the scheme damps rapid oscillations that are poorly resolved by the time step. At each load or time increment, we solve the nonlinear equilibrium equations by Newton iteration, and load continuation, step reduction and a line search control large updates. Krylov tolerances adapt to nonlinear progress following the inexact-Newton principle~\cite{eisenstat1996forcing}. The Krylov method follows the assembled tangent: conjugate gradients (CG) when it is symmetric to round-off, which holds for the internal stiffness and for a follower pressure on a closed surface, and otherwise the generalized minimal residual method (GMRES) with multigrid or stabilised biconjugate gradients (BiCGStab) with nodal block-Jacobi preconditioning. The benchmark problems use nodal block-Jacobi preconditioning, and the anatomical simulations use the multigrid preconditioner of Section~\ref{sec:gpu-implementation}.

In the coupled problem, pressure corrections must satisfy both force balance and cavity-volume compatibility. Let $\vect R_u$ denote the time-discrete mechanical residual, with $\vect u$ now collecting nodal displacements, and let $\vect r_V$ collect the four residuals of Eq.~\eqref{eq:volume-constraint}. A Newton correction satisfies
\begin{equation}
 \begin{bmatrix}\vect A_u&\vect B_p\\\vect G_u&\vect D_p\end{bmatrix}
 \begin{bmatrix}\delta\vect u\\\delta\vect p\end{bmatrix}
 =-\begin{bmatrix}\vect R_u\\\vect r_V\end{bmatrix},
 \label{eq:bordered}
\end{equation}
where $\vect A_u=\partial\vect R_u/\partial\vect u$,
$\vect B_p=\partial\vect R_u/\partial\vect p$,
$\vect G_u=\partial\vect V^{\mathrm{3D}}/\partial\vect u$ and
$\vect D_p=-\partial\vect V^{\mathrm{0D}}/\partial\vect p$.
Eliminating the displacement correction by a Schur complement~\cite{augustin2021closedloop} yields a $4\times4$ pressure system, and the displacement correction is then recovered by back-substitution:
\begin{align}
 \left(\vect D_p-\vect G_u\vect A_u^{-1}\vect B_p\right)\delta\vect p
 &=-\vect r_V+\vect G_u\vect A_u^{-1}\vect R_u,
 \label{eq:schur}\\
 \delta\vect u&=-\vect A_u^{-1}\vect R_u
               -\vect A_u^{-1}\vect B_p\,\delta\vect p.
 \label{eq:schur-recovery}
\end{align}
The action of $\vect A_u^{-1}$ is evaluated through mechanical solves with the same displacement operator and preconditioner, without forming a matrix inverse. Computing the displacement response to a unit pressure change in each chamber requires four linear solves; reusing these responses across Newton corrections and time steps reduces each correction to one large displacement solve for the current force residual and a $4\times4$ pressure solve. The circulatory sensitivity $\vect D_p$ is obtained by centred finite differences of the integrated chamber volumes with respect to the trial endpoint pressures. Algorithm~\ref{alg:coupled-step} summarises one coupled electromechanical time step from $t_n$ to $t_{n+1}=t_n+\Delta t_m$, advancing cellular and contraction substeps first and accepting the mechanical step once both force balance and chamber-volume compatibility meet their prescribed tolerances.

\begin{algorithm}[!t]
 \caption{One electromechanical time step from $t_n$ to $t_{n+1}=t_n+\Delta t_m$}
 \label{alg:coupled-step}
 \small
 \begin{algorithmic}[1]
  \REQUIRE Accepted states $(\vect u^n, \vect p^n, \vect y^n)$, cellular states $(V_m^n,\vect w^n,\vect z^n)$, and fibre-stretch history $(\lambda_f^{n-1},\lambda_f^n)$.
  \STATE Advance $(V_m,\vect w)$ and $\vect z$ from $t_n$ to $t_{n+1}$ in substeps $\Delta t_e$ using interpolated lagged stretch from $(\lambda_f^{n-1},\lambda_f^n)$ (Section~\ref{sec:contraction}).
  \STATE Average nodal values elementwise to form fixed $\widehat T_a$, $K_a$ and $\lambda_f^{\mathrm{ref}}=\lambda_f^n$.
  \STATE Set $m\leftarrow 0$ and initialise trial iterates $\vect u^{(0)}=\vect u^n$, $\vect p^{(0)}=\vect p^n$.
  \REPEAT
   \STATE Integrate Eq.~\eqref{eq:circulation-state} from $\vect y^n$ over $[t_n,t_{n+1}]$ with linear pressure interpolation from $\vect p^n$ to $\vect p^{(m)}$ to obtain $\vect y^{(m)}$ and $\vect V^{\mathrm{0D}}(\vect p^{(m)})$.
   \STATE Evaluate $\vect R_u(\vect u^{(m)},\vect p^{(m)})$ using Eq.~\eqref{eq:active-stabilisation} and $\vect r_V(\vect u^{(m)},\vect p^{(m)})=\vect V^{\mathrm{3D}}(\vect u^{(m)})-\vect V^{\mathrm{0D}}(\vect p^{(m)})$.
   \IF{$\|\vect R_u\|>\varepsilon_u$ or $\|\vect r_V\|>\varepsilon_V$}
    \STATE Solve Eqs.~\eqref{eq:schur}--\eqref{eq:schur-recovery} for $(\delta\vect p,\delta\vect u)$ using preconditioned mechanical solves.
    \STATE Update $\vect u^{(m+1)}=\vect u^{(m)}+\alpha\,\delta\vect u$, $\vect p^{(m+1)}=\vect p^{(m)}+\alpha\,\delta\vect p$ (line-search factor $\alpha\in(0,1]$); $m\leftarrow m+1$.
   \ENDIF
  \UNTIL{$\|\vect R_u\|\le\varepsilon_u$ and $\|\vect r_V\|\le\varepsilon_V$}
  \STATE Set $(\vect u^{n+1},\vect p^{n+1},\vect y^{n+1})\leftarrow(\vect u^{(m)},\vect p^{(m)},\vect y^{(m)})$ and update $\lambda_f^{n+1}$.
 \end{algorithmic}
\end{algorithm}

\subsection{Single-GPU implementation}
\label{sec:gpu-implementation}

Two operations in Eqs.~\eqref{eq:bordered}--\eqref{eq:schur-recovery} determine whether coupled four-chamber electromechanics fits on a single GPU: repeated assembly of finite-strain tangents over millions of elements within device memory, and solution of the resulting large, nearly incompressible linear systems with iteration counts that grow little under mesh refinement. TorchCor~2.0 implements both with PyTorch tensor operations, without hand-written GPU kernels, and keeps all mesh-sized data on the device.

In the total-Lagrangian formulation, mesh connectivity fixes the sparsity pattern of the tangent matrix $\vect A_u$ throughout a simulation. Assembly is therefore divided into a symbolic phase, performed once on the GPU, and a numerical phase repeated at every Newton correction. The symbolic phase builds the compressed sparse row (CSR) structure, the maps from element entries to matrix entries, the boundary-constraint masks and the constant mass and support matrices. The numerical phase evaluates element residuals and tangents in compiled, memory-bounded batches and adds them to the CSR values in place, with no intermediate transfer to the host.

Residuals and global linear algebra use double precision. Element tangents may instead be evaluated and contracted in single precision and converted to double precision as they are added to the matrix; each element's internal stiffness, symmetric in exact arithmetic, is symmetrised to remove rounding asymmetry. Because the tangent determines how quickly Newton iteration converges but not the equilibrium defined by the double-precision residual, this approximation can increase the number of Newton corrections without altering the converged state. The exception is the stiffness-proportional damping force, whose matrix is assembled with the tangent.

Iteration counts under Jacobi-type preconditioners grow with mesh refinement (Section~\ref{sec:numerical-analysis}). The large displacement systems are therefore preconditioned by smoothed-aggregation algebraic multigrid (AMG)~\cite{vanek1996amg}, built and applied on the GPU. Its coarse spaces are constructed from the three translations and three rotations of the solid, which span the near-null space of the elasticity operator and hence the error components that local smoothing reduces slowly. As in assembly, set-up has two stages. A symbolic stage, performed once per sparsity pattern, groups nodes into aggregates~\cite{bell2012amg} and forms the tentative interpolation from the rigid-body modes. A numerical stage then computes the smoothed interpolation operators and the Galerkin coarse matrices from the current tangent. Chebyshev smoothing with nodal blocks keeps each V-cycle symmetric positive definite, so that it can precondition CG, and the coarsest system is solved directly. To share its cost across corrections, the numerical stage is repeated every third Newton correction, and after a rejected iterate or a change of time step. Supplementary Section~S1.7 gives the aggregation, smoothing and memory-management details.

Within each coupled time step (Algorithm~\ref{alg:coupled-step}), work is divided by problem size to limit host--device communication. All mesh-sized operations remain on the GPU: the cellular and contraction substeps, nonlinear assembly, the preconditioned Krylov solves, the stored unit-pressure displacement responses and the integration of cavity volumes. The Krylov solvers read their convergence tests back to the host only periodically. The 14-variable circulation model and the $4\times4$ pressure system of Eq.~\eqref{eq:schur} run on the CPU, so the two processors exchange only chamber pressures, cavity volumes and the entries of the pressure system at each Newton correction.

\section{Results}
\label{sec:results}

We first illustrate monodomain propagation in three cardiac geometries and compare twelve-lead ECGs with a reference simulation. We then verify passive, active and dynamic mechanics against community benchmarks, compare four-chamber electromechanics with reference pressure--volume trajectories, and examine the numerical convergence and linear-solver performance of the coupled model.

\subsection{Electrical propagation in cardiac geometries}
\label{sec:ep-results}

\begin{figure}[!b]
 \centering
 \includegraphics[width=\linewidth]{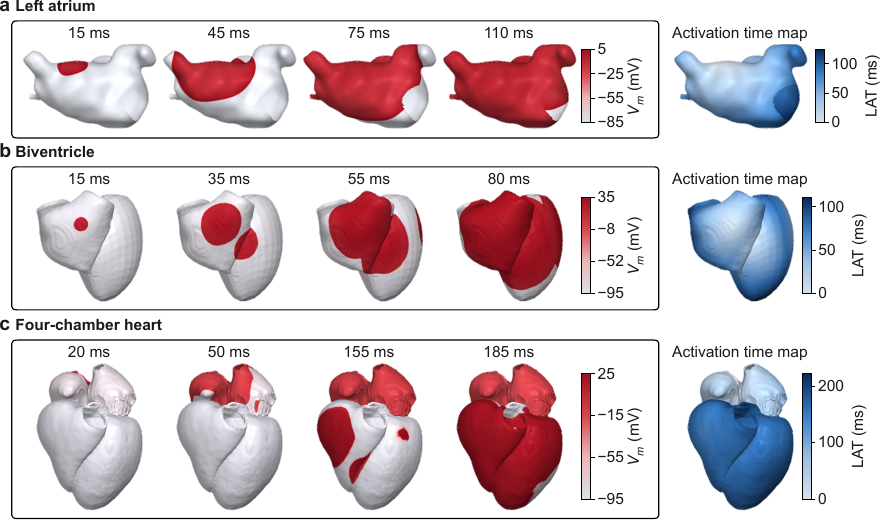}
 \caption{Monodomain propagation in three anatomical settings, viewed anteriorly. (a) Left atrial surface with Courtemanche--Ramirez--Nattel kinetics, stimulated near the insertion of Bachmann's bundle. (b) Biventricle with ten Tusscher--Panfilov kinetics, stimulated at three left-ventricular sites at 0~ms and two right-ventricular sites at 5~ms. (c) Four-chamber conducting anatomy with Courtemanche kinetics in the atria and ToR-ORd kinetics in the ventricles; sinoatrial stimulation at 0~ms precedes ventricular stimulation at 130~ms. Boxed panels show transmembrane potential at the indicated times. Right-hand panels show local activation time (LAT), obtained by interpolating the first upward crossing of $-10$~mV between 1-ms voltage samples. Each row has its own colour scale.}
 \label{fig:ep}
\end{figure}

Figure~\ref{fig:ep} shows monodomain propagation on left atrial, biventricular and four-chamber meshes. The left atrial surface mesh (660,557 nodes) is one of the 100 patient-specific models of Roney et al.~\cite{roney2022recurrence} and uses Courtemanche--Ramirez--Nattel kinetics~\cite{courtemanche1998atrial}. Stimulation near the insertion of Bachmann's bundle initiates a wave that spreads over the atrial surface, with a total activation time of 124~ms. The biventricular volumetric mesh (637,480 nodes) uses ten Tusscher--Panfilov kinetics~\cite{tentusscher2006alternans}. We approximate His--Purkinje activation using three left-ventricular and two right-ventricular early activation sites~\cite{strocchi2022conductionpacing}, stimulated at 0 and 5~ms, respectively, consistent with human mapping measurements~\cite{durrer1970totalexcitation}. The resulting fronts spread through the ventricular walls and merge, with a total activation time of 111~ms. The four-chamber mesh (680,978 conducting-tissue nodes) combines Courtemanche kinetics in the atria with ToR-ORd kinetics~\cite{tomek2019torord} in the ventricles, separated by an electrically insulating atrioventricular plane. With sinoatrial stimulation at 0~ms and ventricular stimulation at 130~ms, the latest nodal activation occurs at 222~ms. Numerical settings are given in Supplementary Section~S2, and single-cell responses and re-entrant waves for nine of the implemented excitation models, including the recent human ventricular T-World model~\cite{tomek2026tworld}, are shown in Supplementary Section~S3.

\subsection{Twelve-lead ECG in a heart--torso model}
\label{sec:ecg-results}

\begin{figure}[!t]
 \centering
 \includegraphics[width=\linewidth]{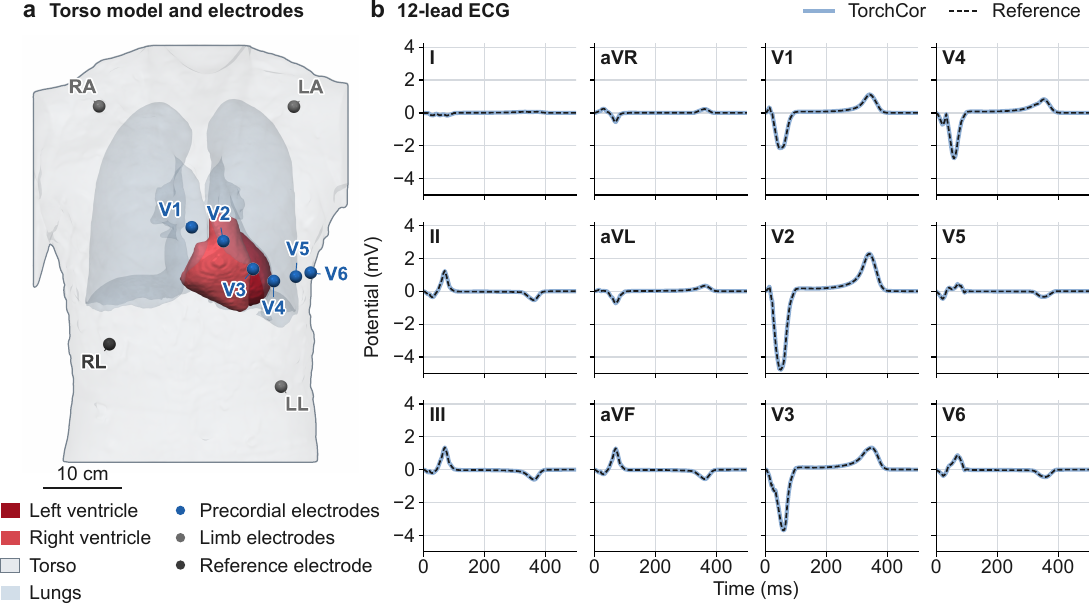}
 \caption{From ventricular excitation to the twelve-lead ECG. (a) The heart--torso anatomy used by Cicci et al.~\cite{cicci2026personalising}, including the ventricles, torso, lungs and ten electrode locations. (b) TorchCor potentials (solid blue) and the reference forward-simulation signals (dashed black) over 0--500~ms. The simulations use matched physical inputs, and the traces are plotted without time shifts or amplitude normalisation.}
 \label{fig:ecg}
\end{figure}

We simulated ventricular excitation in the healthy adult heart--torso model of Cicci et al.~\cite{cicci2026personalising} (2,588,142 nodes and 14,104,694 tetrahedra), using the same anatomy, electrode locations, conductivities, stimulation and ten Tusscher--Panfilov epicardial kinetics~\cite{tentusscher2006alternans} as the reference forward simulation (Fig.~\ref{fig:ecg}a). The transmembrane voltages were combined with the lead fields to compute the twelve-lead ECG over 500~ms (Fig.~\ref{fig:ecg}b). The root mean square (RMS) difference from the reference averaged 6.3~$\mu$V across the twelve leads, with a maximum per-lead value of 12.3~$\mu$V, whereas the peak-to-peak amplitudes of the reference leads range from a few hundred to several thousand microvolts. The mean Pearson correlation across leads rounds to 1.00. Agreement in both limb and precordial leads tests the excitation and volume-conductor calculations through different projections of the same myocardial sources. Mesh, time-step and solver settings are specified in Supplementary Section~S2.

\subsection{Passive, active and dynamic mechanics}
\label{sec:mechanics-results}

\begin{figure}[!t]
 \centering
 \includegraphics[width=\linewidth]{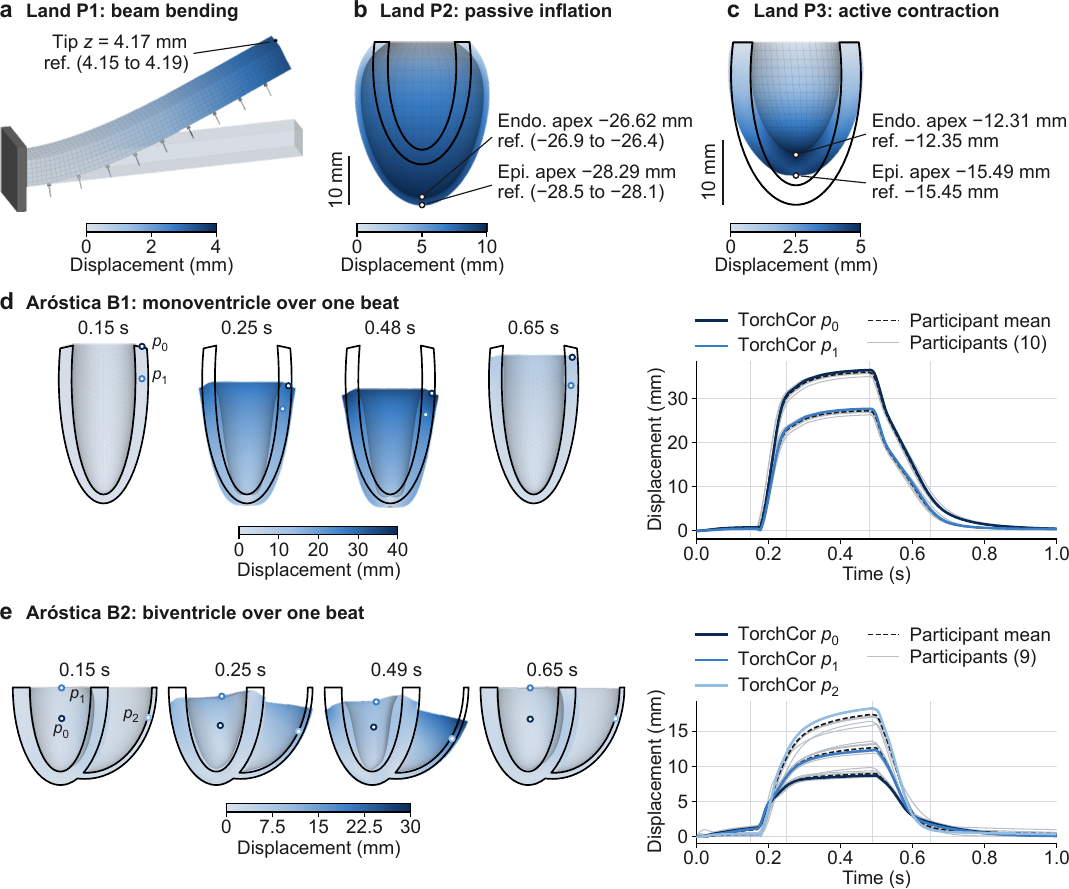}
 \caption{Verification of passive, active and dynamic mechanics. (a--c) Land et al.~\cite{land2015mechanics} benchmarks: pressure-driven beam bending (P1), passive ellipsoidal inflation (P2) and active ellipsoidal contraction under cavity pressure (P3). Colours indicate displacement magnitude; labelled coordinates are compared with the published solutions. The displayed P1 and P2 reference intervals are rounded; the P3 reference values are from the refined FEniCS solution of Land et al.~\cite{land2015mechanics}. (d,e) Ar\'ostica et al.~\cite{arostica2025benchmark} monoventricular (B1) and biventricular (B2) problems under combined pressure and activation. Snapshots show deformation at the indicated times; black lines in (b--e) outline the undeformed geometry, and vertical grey lines in the probe plots mark the snapshot times. Probe plots show displacement magnitudes for TorchCor (coloured) and individual participants (grey), together with the magnitude of the participant-mean displacement vector (dashed black). Ten participant curves are available for B1 and nine for B2. Table~\ref{tab:dynamic-errors} compares the full displacement vectors.}
 \label{fig:mechanics}
\end{figure}

We verified equilibrium deformation with the three quasistatic problems of Land et al.~\cite{land2015mechanics}: pressure-driven beam bending (P1), passive ellipsoidal inflation (P2) and active ellipsoidal contraction under cavity pressure (P3) (Fig.~\ref{fig:mechanics}a--c). All three use the specified Guccione response, quadratic hexahedral displacements and mixed volume constraints. The computed P1 beam-tip coordinate (4.17~mm) lies within the published interval of 4.15--4.19~mm, and the P2 endocardial and epicardial apex coordinates ($-26.62$ and $-28.29$~mm) lie within the reference intervals $[-26.9,-26.4]$ and $[-28.5,-28.1]$~mm. For P3, the endocardial and epicardial apex coordinates ($-12.31$ and $-15.49$~mm) each differ by less than 0.04~mm (under 0.3\%) from the refined FEniCS solution ($-12.35$ and $-15.45$~mm).

We then verified the time-dependent response, including inertia and viscosity, with the monoventricular (B1) and biventricular (B2) problems of Ar\'ostica et al.~\cite{arostica2025benchmark}, in which prescribed cavity pressures and active stress drive the deformation over a loading cycle. Both use the prescribed Holzapfel--Ogden law and quadratic tetrahedra. Table~\ref{tab:dynamic-errors} compares the full displacement vectors at the probes of Fig.~\ref{fig:mechanics}(d,e) through the relative discrepancy (RED) of Ar\'ostica et al., which averages the relative differences from the participant-mean displacement over the loading cycle. At all five probes, TorchCor's RED falls within the range of the benchmark participants' values. The largest value, 0.36 at biventricular probe $p_2$, occurs where the participant values also spread most widely (0.28--1.89); at the other four probes, TorchCor's RED ranges from 0.05 to 0.12. These comparisons support the passive, active and dynamic formulations on the tested quadratic discretisations; the anatomical calculation below examines their coupling on linear tetrahedra.

\begin{table}[!t]
 \centering
 \caption{Relative discrepancy (RED) in the displacement vectors at the five probes in the dynamic mechanics benchmarks. At each probe, the reference trajectory is the mean of the published participants' displacement vectors at each sampled time. The final column gives the range of individual participant RED values computed against this same trajectory.}
 \label{tab:dynamic-errors}
 \begin{tabular}{llrr}
 \toprule
 Problem & Probe & TorchCor RED & Participant range\\
 \midrule
 Monoventricle B1 & $p_0$ & 0.05 & 0.05--0.17\\
                  & $p_1$ & 0.06 & 0.06--0.23\\
 Biventricle B2   & $p_0$ & 0.12 & 0.10--1.00\\
                  & $p_1$ & 0.09 & 0.08--0.56\\
                  & $p_2$ & 0.36 & 0.28--1.89\\
 \bottomrule
 \end{tabular}
\end{table}

\FloatBarrier
\subsection{Four-chamber electromechanics}
\label{sec:em-results}

In the four-chamber simulation, the pressure loading each chamber wall evolves with myocardial deformation and blood flow through the systemic and pulmonary circulations. We used an anatomy from the hypertrophic cardiomyopathy study of Rodero et al.~\cite{rodero2026remodeling}, with passive and active material properties, activation sites, boundary conditions and circulation parameters matched to the reference simulation of that study. The mesh comprised 552,171 nodes and 2,842,641 linear tetrahedra, giving 1,656,513 displacement degrees of freedom. Reaction--eikonal wave-arrival times set the onset of a depolarising current at each myocardial node, and we computed the resulting action potentials with the ToR-ORd-dynCl model~\cite{tomek2020dyncl} in the ventricles and the Courtemanche model~\cite{courtemanche1998atrial} in the atria. The resulting calcium transients drove active tension through the Land contraction model~\cite{land2017contraction}. Ionic and contraction states were initialised by pacing each cell model to steady state in isolation, and the stress-free configuration was recovered independently; no initial state was taken from the reference simulation. We simulated five beats at a basic cycle length of 833~ms and compared the fifth beat with the reference. Initialisation, unloading and time-integration settings are detailed in Supplementary Section~S2.

\begin{figure}[!t]
 \centering
 \includegraphics[width=\linewidth]{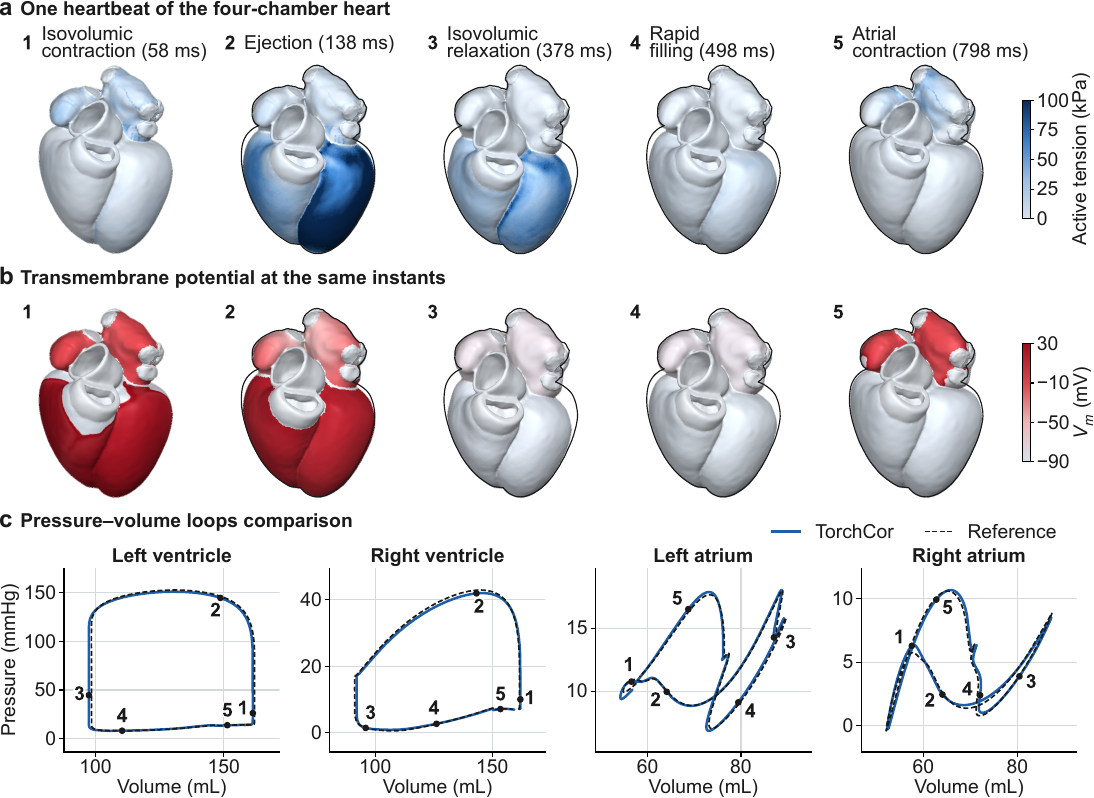}
 \caption{A coupled electrical and mechanical cycle in the four-chamber anatomy from Rodero et al.~\cite{rodero2026remodeling}. The fifth 833-ms cycle is shown, with times measured from its ventricular onset. (a) Deformed configurations coloured by active tension at 58, 138, 378, 498 and 798~ms, spanning the left-ventricular phases of near-isovolumic contraction, ejection, isovolumic relaxation, rapid filling and atrial contraction. (b) Transmembrane potential at the same instants. Non-excitable structures are grey. Black outlines indicate the first displayed configuration (58~ms). Common views and scales within each row permit comparison of the evolving fields and chamber shapes. (c) Four-chamber pressure--volume loops from TorchCor (solid blue) and the reference simulation (dashed black). Numbered markers connect the five field snapshots to their positions on the loops.}
 \label{fig:em}
\end{figure}

Ventricular tension is elevated during ejection and persists as the tissue repolarises (Fig.~\ref{fig:em}a,b). Across the four chambers, fifth-cycle RMS differences from the reference range from 0.48 to 1.28~mL for volume and from 0.23 to 1.00~mmHg for pressure (Table~\ref{tab:em-errors}; Fig.~\ref{fig:em}c). Both are largest in the left ventricle, where peak pressure reaches 151.0~mmHg compared with 152.7~mmHg in the reference. Neither pressure nor volume is prescribed: both follow from active force generation, finite deformation and flow through the closed circuit, so their agreement tests the coupling beyond the component-level benchmarks. Within the coupled model, the largest difference between a chamber volume computed from wall deformation and the corresponding circulation volume over all 4166 recorded states was below $10^{-7}$~mL, well within the prescribed tolerance of $10^{-3}$~mL, and total blood volume varied by less than $10^{-10}$~mL over the five cycles.

\begin{table}[!t]
 \centering
 \caption{Fifth-cycle pressure--volume agreement with the reference simulation of Rodero et al.~\cite{rodero2026remodeling}. RMS differences use 834 common samples from 3332 to 4165~ms, including both endpoints, without phase shifts or amplitude rescaling.}
 \label{tab:em-errors}
 \begin{tabular}{lrr}
 \toprule
 Chamber & \shortstack{Volume RMS\\difference (mL)} & \shortstack{Pressure RMS\\difference (mmHg)}\\
 \midrule
 Left ventricle & 1.28 & 1.00\\
 Right ventricle & 0.72 & 0.35\\
 Left atrium & 0.48 & 0.23\\
 Right atrium & 0.53 & 0.41\\
 \bottomrule
 \end{tabular}
\end{table}

The five cycles (4165~ms of simulated time) completed in 2.40~h (8643~s) on a single NVIDIA GeForce RTX~5090 GPU, including model set-up, initial loading, single-cell pre-pacing, electrical activation, coupled time integration and output, with a peak device memory use of approximately 19.7 of the available 31.8~GiB. Recovering the unloaded reference geometry took an additional 3.1~min. Updating the 1.66 million displacement unknowns and the four chamber pressures took 6674~s, or 77.2\% of the runtime: an average of 1.60~s per 1-ms mechanical step, with 3.5 Newton corrections per step on average and at most five.

\subsection{Numerical analysis}
\label{sec:numerical-analysis}

\begin{figure}[!htbp]
 \centering
 \includegraphics[width=\linewidth]{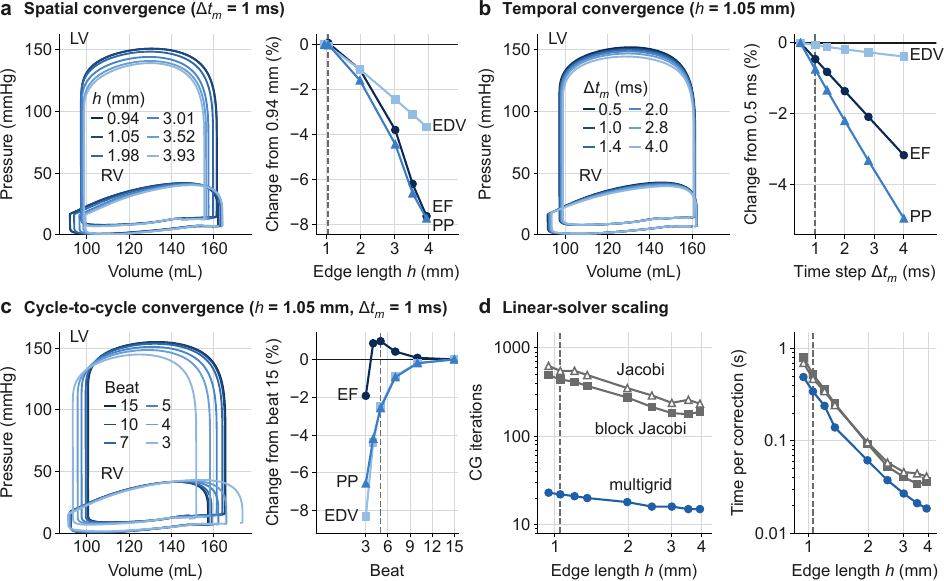}
 \caption{Convergence of the four-chamber electromechanics simulation and scaling of its mechanical linear solver. (a) Mesh refinement at $\Delta t_m=1$~ms ($h$, mean edge length). (b) Time-step refinement at $h=1.05$~mm. (c) Beats 3--15 at $h=1.05$~mm and $\Delta t_m=1$~ms. Left: left (LV) and right (RV) ventricular pressure--volume loops, in the fifth beat in (a) and (b); darker lines denote finer meshes, smaller steps or later beats. Right: relative change in LV ejection fraction (EF), peak pressure (PP) and end-diastolic volume (EDV) from the finest mesh, the 0.5-ms step or beat 15; additional meshes and mesh--time-step combinations not plotted lie within 0.22 percentage points of the shown curves. (d) Conjugate gradient iterations to a relative residual of $10^{-3}$ (left) and linear-solver time per Newton correction, including preconditioner set-up (right), for one Newton system per mesh. Dashed lines mark the four-chamber setting ($h=1.05$~mm, $\Delta t_m=1$~ms, beat 5). }
 \label{fig:convergence}
\end{figure}

We assessed spatio-temporal convergence, cycle-to-cycle convergence and mechanical linear-solver scaling for the four-chamber simulation of Section~\ref{sec:em-results} (Fig.~\ref{fig:convergence}). The baseline mesh (mean edge length $h=1.05$~mm) was resampled across $h=0.94$--3.93~mm; the finest mesh (3.88 million tetrahedra; 2,318,487 displacement unknowns) was the largest that fitted within GPU memory. Five meshes with $h\le1.51$~mm were run with mechanical time steps $\Delta t_m=0.5$--4~ms and the coarser meshes with $\Delta t_m=1$~ms, with all other settings as in Section~\ref{sec:em-results}. Three additional remeshed variants at $h=1.01$--1.09~mm isolated the sensitivity to remeshing near the baseline resolution. Where resampling bridged the insulating layer between atrial and ventricular tissue, the bridging atrial elements were made passive. Discretisation and beat convergence were quantified using fifth-beat left-ventricular (LV) ejection fraction (EF), peak pressure (PP) and end-diastolic volume (EDV).

Near the baseline resolution, global ventricular outputs showed low sensitivity to mesh size (Fig.~\ref{fig:convergence}a). Across the four meshes at $h=1.01$--1.09~mm (the baseline mesh and three remeshed variants), LV EF, PP and EDV differed from the finest mesh ($h=0.94$~mm) by at most 0.10\%. Coarser meshes underestimated all three metrics, by up to 1.6\% at $h=1.98$~mm and 7.7\% at $h=3.93$~mm, partly because thin structures such as the fast-conducting endocardial layer lose volume during resampling. Right-ventricular (RV) EF and PP behaved similarly, whereas atrial EF was more sensitive to mesh resolution, differing from the finest mesh by up to 0.5\% at $h=1.01$--1.09~mm and 3.2\% at $h=1.51$~mm. With respect to the time step, LV outputs converged at approximately first order in $\Delta t_m$ (fitted exponents 0.83--1.00; Fig.~\ref{fig:convergence}b), consistent with the one-step lag of the fibre stretch used to update active tension (Algorithm~\ref{alg:coupled-step}). At $\Delta t_m=1$~ms, LV EF, PP and EDV were 0.46\%, 0.75\% and 0.06\% lower than at 0.5~ms, and 0.9\%, 1.6\% and 0.15\% below the fitted limit $\Delta t_m\to0$. Overall, relative to the finest spatio-temporal discretisation ($h=0.94$~mm, $\Delta t_m=0.5$~ms), the baseline setting ($h=1.05$~mm, $\Delta t_m=1$~ms) differed by $-0.38\%$ in EF, $-0.74\%$ in PP and $-0.12\%$ in EDV; for EF and PP, this discrepancy was dominated by the time step.

Extending the baseline simulation to 15 beats (Fig.~\ref{fig:convergence}c) showed that the haemodynamic state had not yet reached a periodic limit cycle by beat 5 (evaluated in Section~\ref{sec:em-results} to match the five-beat protocol of Rodero et al.~\cite{rodero2026remodeling}). Relative to beat 15, fifth-beat LV EDV and PP were 2.5\% and 2.6\% lower and EF was 1.0\% higher; by beat 10, all three metrics differed from beat 15 by only 0.08--0.20\%. The difference between LV and RV stroke volumes, which vanishes in a periodic state, fell from $-6.3$~mL in beat 5 to $-0.04$~mL in beat 15. For PP and EDV, this beat-to-beat transient exceeded the discretisation error; for EF, it was comparable to the time-step error (1.0\% versus 0.9\%).

Each Newton correction requires solving a linear system with the tangent stiffness matrix, which has 1.66 million unknowns on the baseline mesh. All four-chamber simulations used the conjugate gradient (CG) method preconditioned by smoothed-aggregation algebraic multigrid with six rigid-body modes (Section~\ref{sec:gpu-implementation}), with its coarse-level operators rebuilt numerically at every third correction while reusing the aggregation structure. We saved the system from the first Newton correction at 150~ms of beat 1 on nine meshes spanning $h=3.93$ down to $0.94$~mm (44,115 to 2,318,487 unknowns; Fig.~\ref{fig:convergence}d). Over this 53-fold increase in problem size, multigrid needed 15 to 23 CG iterations to reach a relative residual of $10^{-3}$, whereas iteration counts with block Jacobi and Jacobi grew from 189 and 234 on the coarsest mesh to 492 and 626 on the finest. Including preconditioner set-up, multigrid reduced the linear-solver time per Newton correction by a factor of 1.4--2.2 relative to either Jacobi preconditioner on every mesh. In the coupled four-chamber simulation, neither Jacobi preconditioner completed initial inflation within the limit of 1000 Krylov iterations per solve.

\section{Discussion}
\label{sec:discussion}

Myocardial excitation has consequences both at the body surface and within the circulation. In the heart--torso model, the conductivity of the surrounding tissues shapes the contribution of myocardial currents to each ECG lead. In the four-chamber model, excitation initiates contraction, which displaces blood through a closed-loop lumped-parameter circulation. The resulting pressures act back on the chamber walls and influence their motion during filling and ejection. TorchCor~2.0 represents both interactions within a common GPU finite element framework, so that the electrical signature of an activation sequence can be examined alongside its mechanical and haemodynamic consequences.

Earlier open-source finite element frameworks established that electrical excitation and tissue deformation could be studied together~\cite{mirams2013chaste,gerach2021digitaltwins}. In TorchCor, a myocardial material law implemented in PyTorch can be tested under the quasistatic and dynamic benchmark problems of Land et al. and Ar\'ostica et al.~\cite{land2015mechanics,arostica2025benchmark}, which are included in the open code, and then used unchanged in an anatomical heart model, where chamber pressures remain free to respond through the circulation.

Coupling the heart to the circulation introduces a physical constraint that agreement with a reference simulation alone cannot establish: blood entering or leaving a chamber must account for the change in volume enclosed by its moving wall~\cite{augustin2021closedloop,regazzoni2022closedloop}. In the four-chamber simulation, the volumes obtained from these two descriptions agreed to well within the prescribed tolerance, and agreement with the reference pressure--volume trajectories and with twelve reference ECG leads further checks, under matched physical inputs, the timing and magnitude of the computed responses.

The coupled mechanical solve accounted for 77.2\% of the runtime and is the primary target for optimisation in repeated calculations. Algebraic multigrid preconditioning with six rigid-body modes was essential for both robustness and scaling across mesh sizes, while reusing the pressure responses and multigrid aggregates and evaluating element tangents in single precision kept every step converging to its prescribed tolerances within a single-GPU budget. Previous four-chamber calibration studies capped the nonlinear solver at one or two Newton corrections per step to reduce runtime~\cite{strocchi2023gsa,strocchi2026integrating}. TorchCor instead runs to full convergence while keeping five cardiac cycles tractable on a single GPU. As shown in Section~\ref{sec:numerical-analysis}, accuracy at the baseline resolution is governed primarily by the mechanical time step and the number of simulated beats rather than by further mesh refinement. A direct performance comparison with another solver would require matched physical models, resolution and convergence tolerances.

Several limitations remain. The reaction--eikonal model provides wave-arrival times for paced activation, but when recovery alters propagation, as in conduction block or re-entry, the monodomain formulation is required. Fibre stretch modulates active tension, but mechano-electric feedback to the electrophysiology model, demonstrated by Augustin et al.~\cite{augustin2016wholeheart} through stretch-dependent calcium binding to troponin~C, remains to be implemented. Studying the effect of wall motion on the ECG would require the electrical sources and conductor geometry to follow the deformation, and questions about intracavitary flow or valve deformation require spatial models of those processes, as in GPU-accelerated fluid--structure--electrophysiology simulations~\cite{viola2023gputwins}. Finally, the anatomical calculation uses linear tetrahedra whereas the mechanical benchmarks use quadratic elements, and our convergence study focused on global chamber metrics in a single anatomy. Assessing quadratic elements and spatio-temporal convergence across multiple anatomies would establish how well regional strain and stress are resolved, and comparison with independent measurements of deformation and electrical activity would test whether the mechanisms inferred from the simulations are observed in the heart~\cite{rodero2023review}.

\section{Conclusions}
\label{sec:conclusions}

TorchCor~2.0 provides an open, GPU-accelerated finite element platform for coupled multiscale cardiac modelling, uniting cellular excitation, body-surface electrical signatures, finite-strain wall mechanics and closed-loop circulation within a single PyTorch codebase. By making verified, fully converged four-chamber electromechanics tractable on a single workstation GPU, it reduces the traditional trade-off between biophysical detail, numerical rigour and computational accessibility. This lowers the practical barrier to the multi-beat simulation ensembles required for model personalisation, global sensitivity analysis, uncertainty quantification and \textit{in silico} cohort studies. Because models and solvers share a modular tensor representation, new cellular or constitutive models can be implemented, tested against community benchmarks and deployed at the organ scale without low-level GPU programming, directly within the ecosystem used for data analysis, surrogate modelling and scientific machine learning. As an open-source framework, TorchCor~2.0 promotes transparency, reproducibility and wider adoption of organ-scale heart models across computational cardiology.

\section*{Acknowledgements}
\begingroup\raggedright
B.Z. receives support from the UK Engineering and Physical Sciences Research Council (EP/X012603/2). C.R. receives funding from the British Heart Foundation (RG/20/4/34803).
S.A.N. acknowledges support from the UK Engineering and Physical Sciences Research Council (EP/M012492/1, NS/A000049/1, and EP/P01268X/1), the British Heart Foundation (PG/15/91/31812, PG/13/37/30280, SP/18/6/33805), US National Institutes
of Health (NIH R01-HL152256) and the European Research Council (ERC PREDICT-HF 864055).
\par\endgroup

\section*{Code and data availability}
The TorchCor website (\url{https://torchcor.org/}) provides tutorials and downloads of TorchCor Lightning for macOS, Ubuntu and Windows. This graphical desktop interface allows users to download example datasets, run TorchCor simulations locally or on a remote GPU server, and explore results such as twelve-lead ECGs and chamber pressure--volume loops. The TorchCor 2.0 source code is available at  \url{https://github.com/sagebei/torchcor}.

\section*{Declaration of competing interest}
The authors declare that they have no known competing financial interests or personal relationships that could have influenced the work reported in this paper.

\section*{Declaration of generative AI use}
The authors used GPT-6 Astra and Claude Opus 5.5 to help revise the manuscript for clarity, readability, and organisation. All resulting text was
checked and revised by the authors, who remain accountable for
the final article.

\bibliographystyle{elsarticle-num}
\bibliography{references}

\end{document}